 \documentclass[review,3p,times,twocolumn]{elsarticle}
\usepackage{color}
\usepackage{amssymb}
\usepackage{amsmath}

\journal{Journal of Subatomic Particles and Cosmology}

\begin{document}

\begin{frontmatter}

\title{Symmetry Energy Effects on Dense Matter and Neutron Stars}

%\iffalse
\author[label1]{Xuhao Wu} %% Author name
\ead{wuhaobird@gmail.com}
\author[label2]{Min Ju} %% Author name
\ead{jumin@upc.edu.cn}
\author[label3]{Hong Shen} %% Author name
\ead{songtc@nankai.edu.cn}
\affiliation[label1]{organization={School of Science, Yanshan University},%Department and Organization
%           addressline={},
           city={Qinhuangdao},
           postcode={066004},
          % state={},
           country={China}}
\affiliation[label2]{organization={School of Science, China University of Petroleum (East China)},%Department and Organization
%           addressline={50 Yonseiro},
           city={Qingdao },
           postcode={266580},
          % state={},
           country={China}}
\affiliation[label3]{organization={School of Physics, Nankai University},%Department and Organization
%           addressline={},
           city={Tianjin},
           postcode={300071},
          % state={},
           country={China}}
%\fi
\begin{abstract}
We investigate the effects of the nuclear symmetry-energy slope parameter $L$ on neutron-star properties using the NL3L family of relativistic mean-field (RMF) models. 
We examine the mass–radius relations, hadron–quark pasta structures, and thermal profiles of isentropic protoneutron stars. 
The results show that the mass and radial extent of the hadron–quark mixed phase increase with $L$ over the range considered, while the predicted mixed-phase properties depend strongly on the treatment of finite-size effects. 
We further compare temperature profiles of isentropic matter under neutrino-free conditions and at a fixed lepton fraction $Y_L=0.4$.
In neutrino-free matter, the NL3 model predicts lower temperatures than NL3L-50, whereas the two models yield similar temperature profiles at $Y_L=0.4$.
These findings demonstrate that the effects of $L$ extend beyond global neutron-star properties to internal phase structures and thermal properties, with the thermal response depending on the lepton conditions.
\end{abstract}

%% Keywords
\end{frontmatter}

%% Add \usepackage{lineno} before \begin{document} and uncomment 
%% following line to enable line numbers
%% \linenumbers

%% main text
\section{Introduction}
\label{sec:intro}
The nuclear symmetry energy and its density dependence play an important role in determining the equation of state (EOS) of neutron-rich matter and the properties of neutron stars~\cite{Li2014}.
A commonly used quantity to characterize its density dependence around nuclear saturation density is the slope parameter $L$, defined as
\[
L=3n_0\left.\frac{\partial E_{\rm sym}(n_b)}{\partial n_b}\right|_{n_b=n_0},
\]
where $n_0$ is the saturation density of symmetric nuclear matter and $E_{\rm sym}(n_b)$ denotes the nuclear symmetry energy. 
The value of $L$ can influence the radii and internal structures of neutron stars. 
Constraining $L$ and understanding its implications for dense matter therefore provide an important link between nuclear physics and astrophysical observations~\cite{Li2014,Lattimer2023,Tsang2012,Oertel2017}.

At high densities, a transition from hadronic matter to deconfined quark matter may occur in neutron-star interiors~\cite{Wu2019}. 
Taking surface and Coulomb energies into account, this transition can give rise to structured hadron–quark mixed phases, commonly referred to as pasta phases~\cite{Wu2019,Wu2017}. 
Their properties depend on the hadronic EoS, the parameters of the quark matter model, and the treatment of finite-size effects. 
The symmetry energy influences the isospin dependence of hadronic matter and may consequently affect the density range over which pasta structures occur and their distribution within a neutron star.
The effects of the symmetry energy are also relevant to hot neutron stars, especially protoneutron stars formed in the aftermath of core-collapse supernovae~\cite{Wu2025,Nakazato2025}. 

In this work, we investigate the effects of the symmetry-energy slope $L$ using the NL3L family of relativistic mean-field (RMF) models, 
in which a density-dependent $\rho$-meson coupling is introduced to vary $L$.
We examine neutron-star mass–radius relations and the dependence of hadron–quark pasta structures on $L$, and further calculate the temperature profiles of isentropic matter under neutrino-free conditions and at a fixed lepton fraction. 
These results provide a unified comparison of the effects of $L$ on global neutron-star properties, internal phase structures, and thermal profiles.

This paper is arranged as follows.
In Sec.~\ref{sec:eos}, we calculate the mass-radius relation with different parameter sets with symmetry-energy slope $L$.
In Sec.~\ref{sec:pasta}, we explore the hadron-quark mixed phase size in massive neutron stars.
In Sec.~\ref{sec:thermal}, we explore the temperature profile under isentropic conditions in protoneutron stars. 
Finally, the conclusions are presented in Sec.~\ref{sec:conc}.

\section{Effects of the Symmetry Energy on Neutron-Star Mass–Radius Relations}
\label{sec:eos}

\begin{figure}
  \centering
  \includegraphics[scale=0.3]{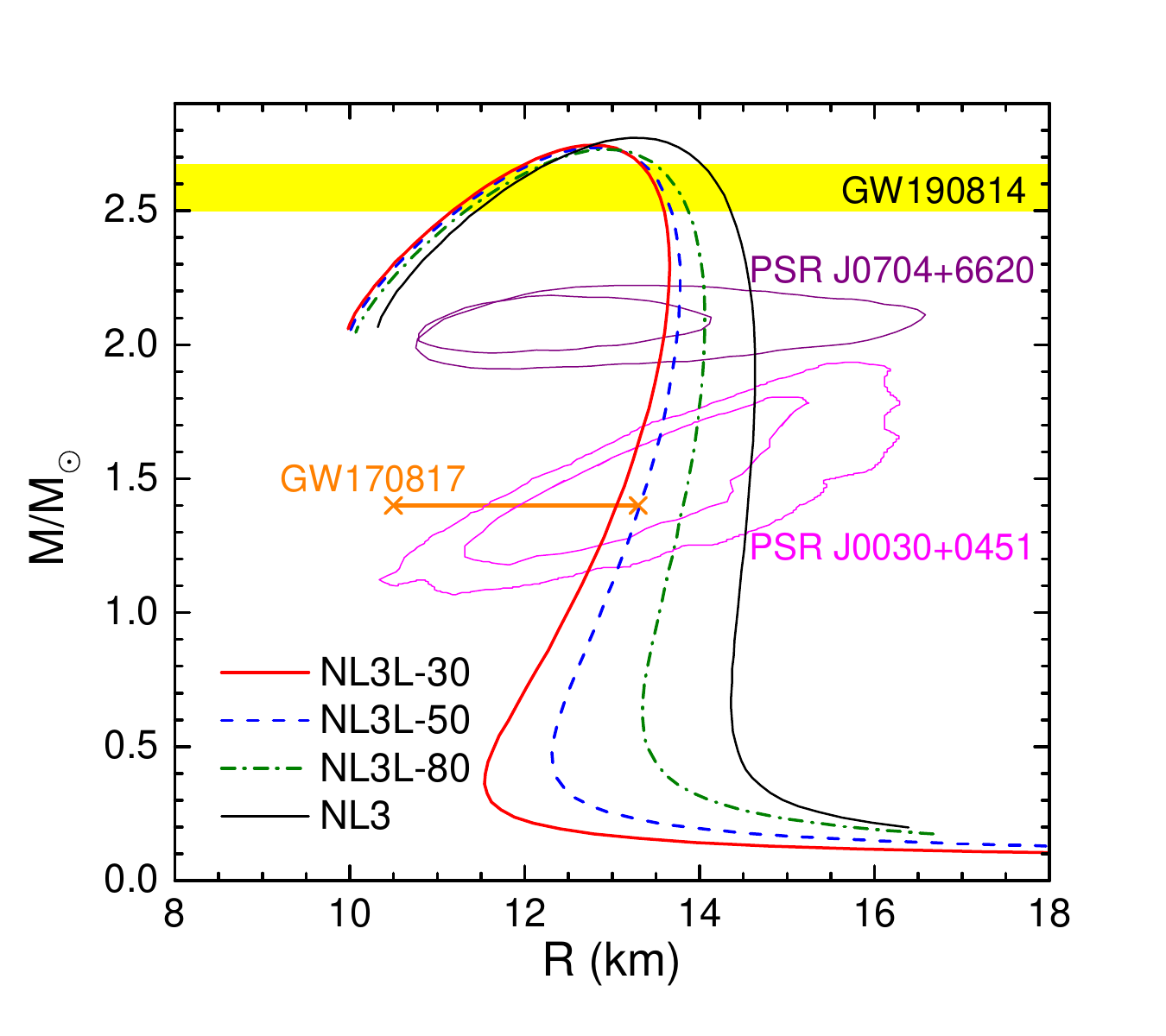}
  \caption{Mass-radius relations of neutron stars for different $L$.
  The curves are compared with observational constraints from PSR J0740+6620, PSR J0030+0451, and GW170817.
  The mass of the secondary component of GW190814 is also indicated for comparison.
  }
  \label{Fig:1}
\end{figure}

To investigate the symmetry-energy slope astrophysical implications, we employ the NL3L family of RMF parameter sets, 
which extends the original NL3 model ($L=118$~MeV) by introducing a density-dependent coupling of the $\rho$ meson~\cite{Wu2021},
$
g_{\rho}(n_b)=g_{\rho}(n_0)\exp\left[-a_{\rho}\left(\frac{n_b}{n_0}-1\right)\right].
$
The parameter $a_\rho$ controls the density dependence of the $\rho$-meson coupling and is adjusted to obtain different values of the symmetry-energy slope. 
Since the $\rho$-meson coupling at saturation density ($g_\rho (n_0)$) remains unchanged, 
the symmetry energy at saturation density and the other nuclear matter saturation properties are preserved, while the slope parameter $L$ is varied.

Fig.~\ref{Fig:1} shows the neutron-star mass as a function of stellar radius for the NL3L parameter family with $L=30, 50$, and $80$~MeV, together with the original NL3 model. 
The curves are compared with observational constraints from PSR J0030+0451~\cite{Miller2019}, PSR J0740+6620~\cite{Riley2021}, and GW170817~\cite{Abbott2018}.
The mass of the secondary component of GW190814~\cite{Abbott2020} is also considered for comparison, assuming that it is a neutron star.
The results demonstrate that the NL3L models with $L=30$ and $50$~MeV are compatible with the observational constraints considered here. 
In comparison, the predicted mass–radius relations depend on the adopted value of $L$, illustrating the sensitivity of the neutron-star properties to the density dependence of the symmetry energy. 

\section{Effects of the Symmetry Energy on Hadron–Quark Pasta Structures}
\label{sec:pasta}

The hadron–quark phase transition in neutron-star matter may proceed through a structured mixed phase when finite-size effects are taken into account~\cite{Wu2019,Wu2017,Ju2021,Ju2025}. 
The competition between surface and Coulomb energies can produce different geometrical configurations, commonly referred to as pasta structures, including droplets, rods, slabs, tubes, and bubbles. 
Their properties depend on the hadronic EoS, the parameters governing the quark phase, and the treatment of finite-size effects.

Using the NL3L family for the hadronic matter, and the modified MIT bag model with vector interactions for quark matter~\cite{Ju2025}, we investigated the dependence of the mixed-phase properties on the symmetry-energy slope $L$. 
The bag constant and vector coupling are fixed at $B^{1/4}=180$~MeV and $G_V=0.2~\mathrm{fm}^2$, respectively.
Two treatments of the mixed phase are compared, the Gibbs construction (GC), with vanishing surface tension, 
and the energy-minimization (EM) method, with a surface tension of $\sigma=40~\mathrm{MeV\,fm^{-2}}$~\cite{Wu2019,Wu2017,Ju2025}.
In the EM method, the equilibrium configurations are determined by minimizing the total energy with respect to the geometrical structure and characteristic size of the pasta phases, considering droplets, rods, slabs, tubes, and bubbles.
Further details can be found in~\cite{Ju2025}.

\begin{figure}
  \centering
  \includegraphics[scale=0.3]{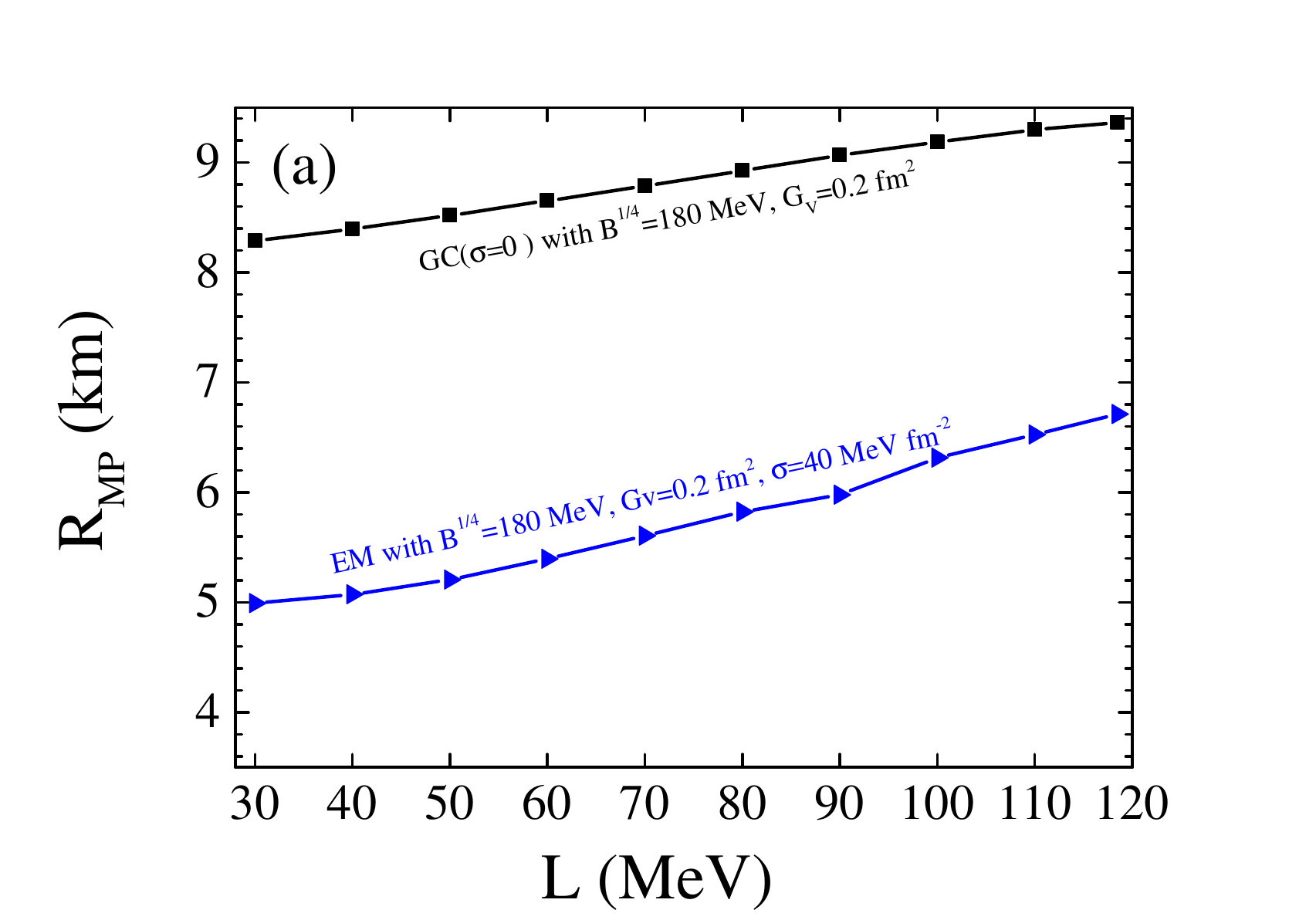}\\
  \includegraphics[scale=0.3]{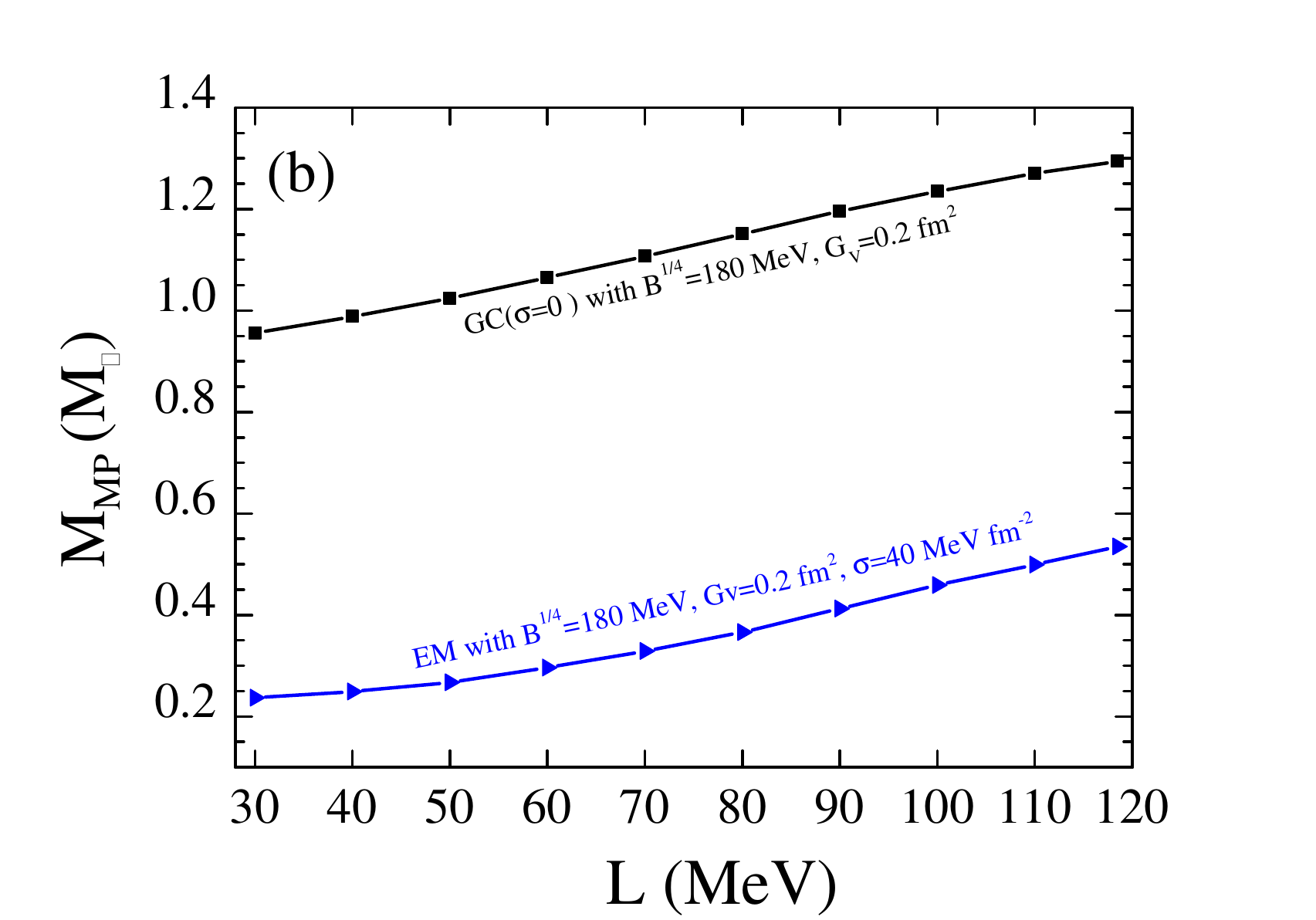}\\
  \includegraphics[scale=0.29]{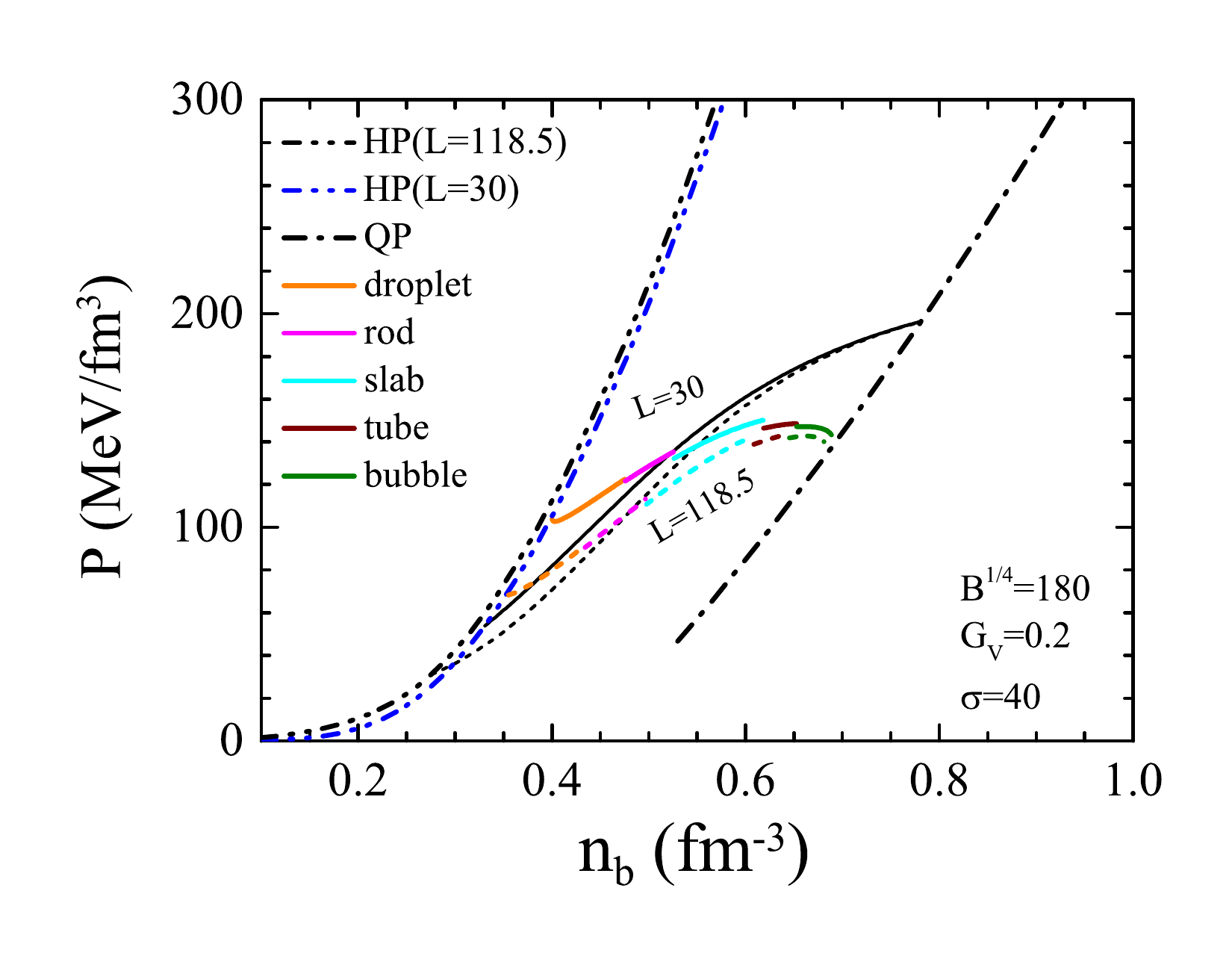}
  \caption{The radial extent (a) and mass (b) of the mixed phase using EM/GC method in the maximum-mass hybrid star as a function of the
symmetry-energy slope $L$.
The pressure as a function of $n_b$ (c) for $L=30$ and $L=118$~MeV under GC and EM.
  }
  \label{Fig:2}
\end{figure}

Fig.~\ref{Fig:2}(a) and (b) shows the radial extent and mass of the mixed phase as functions of $L$.
For both treatments, the mass $M_{\rm MP}$ and the radial extent $R_{\rm MP}$ of the mixed phase increase with $L$ over the range considered. 
However, the quantitative results are strongly dependent on the treatment of finite-size effects. 
In particular, the EM calculation yields a substantially smaller mixed-phase mass and radial extent than the GC calculation. 
The surface and Coulomb contributions modify the equilibrium conditions and reduce the extent of the mixed phase in the EM calculation compared with the GC result for the parameters considered here.
Fig.~\ref{Fig:2}(c) illustrates the EOSs for $L=30$ and $L=118$~MeV.
Increasing $L$ modifies the density dependence of the hadronic EOS, resulting in a lower onset density $n_1$ for the hadron-quark mixed phase, while the transition density $n_2$ to the pure quark phase remains nearly unchanged.
This extends the mixed phase over a broader density interval, extending the radial region occupied by the mixed phase and consequently increasing its mass and radial extent, $M_{\rm MP}$ and $R_{\rm MP}$.
Conversely, the finite-size effect significantly delays $n_1$
and restricts the mixed phase region, ultimately producing smaller $M_{\rm MP}$ and $R_{\rm MP}$ than GC.
This comparison highlights the importance of considering both the hadronic symmetry energy and finite-size effects when assessing the extent of the mixed phase in neutron stars.

\begin{figure}
  \centering
  \includegraphics[scale=0.3]{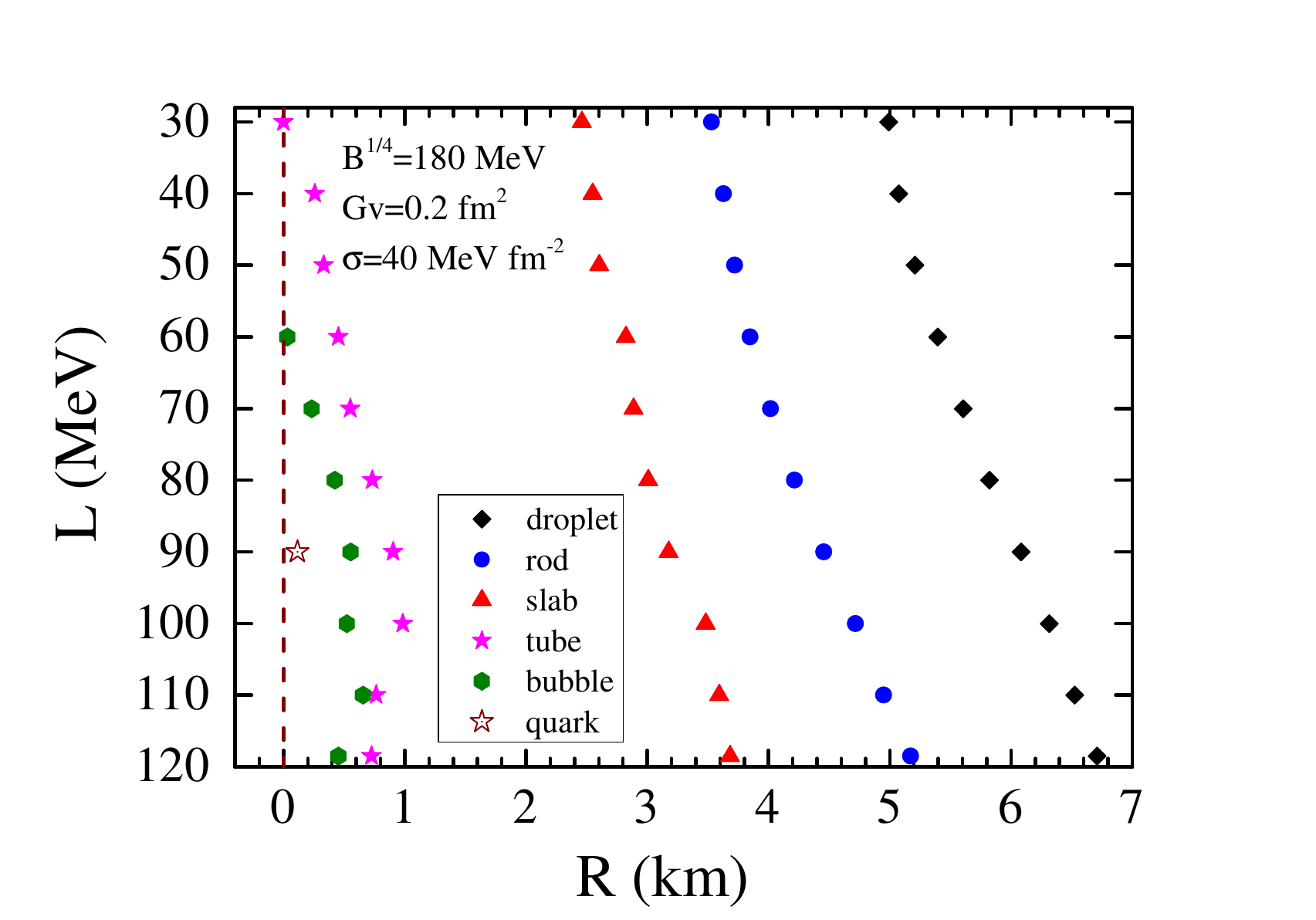}
  \caption{Onset radii of the different pasta configurations and the pure quark phase in the maximum-mass hybrid star, calculated using the EM method. 
  The vertical dashed line indicates the center of the star.
  }
  \label{Fig:3}
\end{figure}

Fig.~\ref{Fig:3} further illustrates how the radial locations of the individual pasta configurations vary with $L$ in the EM calculation. 
The different geometrical structures occupy distinct radial intervals, and their locations shift as the symmetry-energy slope changes. 
These results demonstrate that the influence of $L$ extends beyond the overall size of the mixed phase to the radial distribution of its constituent geometrical configurations.  

\section{Effects of the Symmetry Energy on Proto-Neutron Stars}
\label{sec:thermal}

We further investigate the effects of the symmetry-energy slope $L$ on the thermal properties of proto-neutron stars by calculating the temperature as a function of baryon density under isentropic conditions. 
Newly born neutron stars are initially hot and contain matter whose thermodynamic properties differ substantially from those of cold neutron stars. 
We consider two thermodynamic scenarios: 
neutrino-free matter, characterized by vanishing neutrino $Y_\nu$=0 under $\beta$ equilibrium and matter with fixed lepton fraction $Y_L=Y_e+Y_{\nu_e}$=0.4. 
We include nucleons, electrons, and electron neutrinos, together with their antiparticles, while neglecting photon contributions.
The particle fractions are calculated from the corresponding net number densities.
The temperature profiles are calculated for entropy per baryon $S=1$ and $S=2$, allowing us to examine the dependence on both the symmetry energy parameterization and the entropy of the matter.
Further discussion on the thermal effect can be found in~\cite{Wu2025}.

\begin{figure}
  \centering
  \includegraphics[scale=0.3]{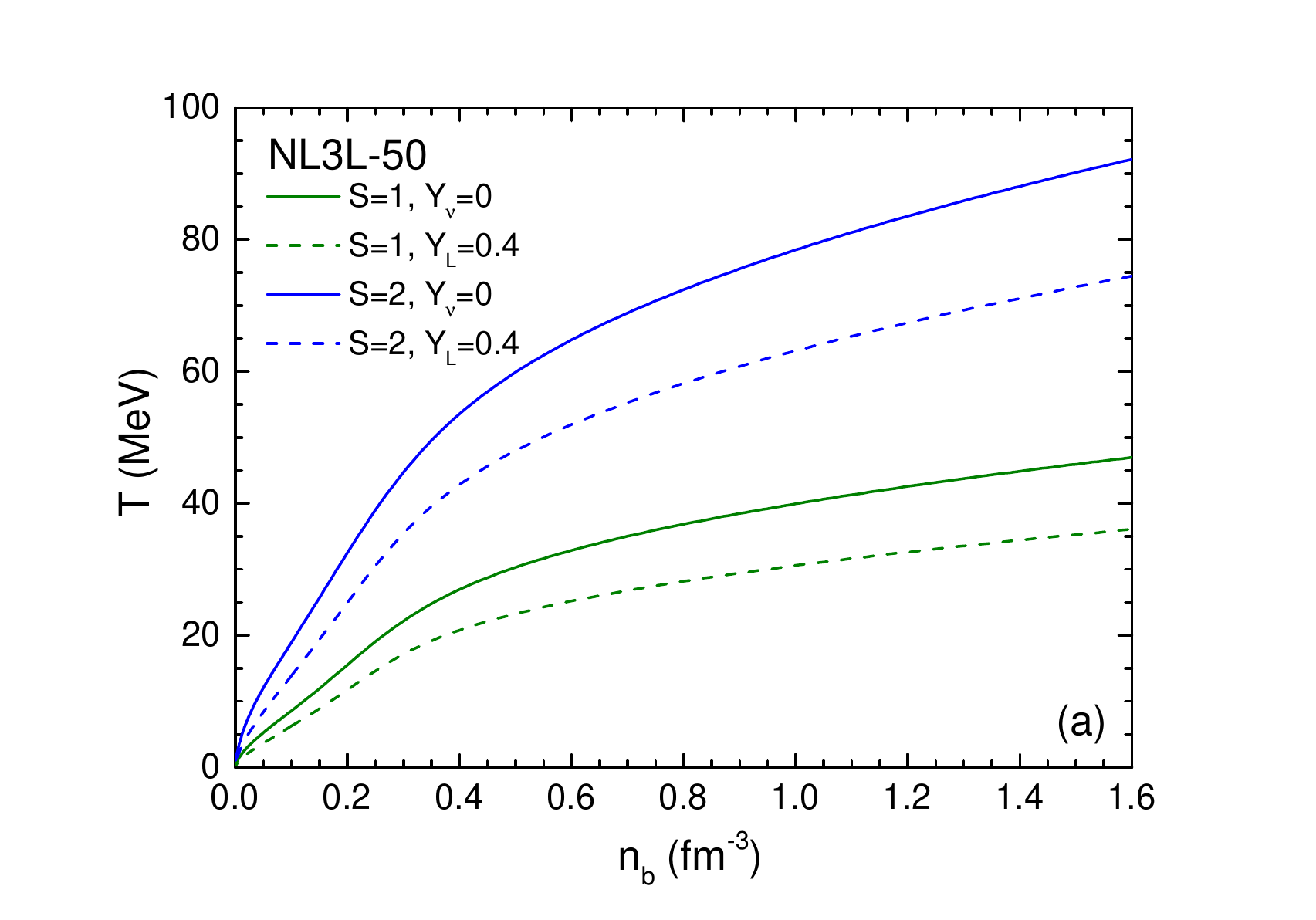}\\
  \includegraphics[scale=0.3]{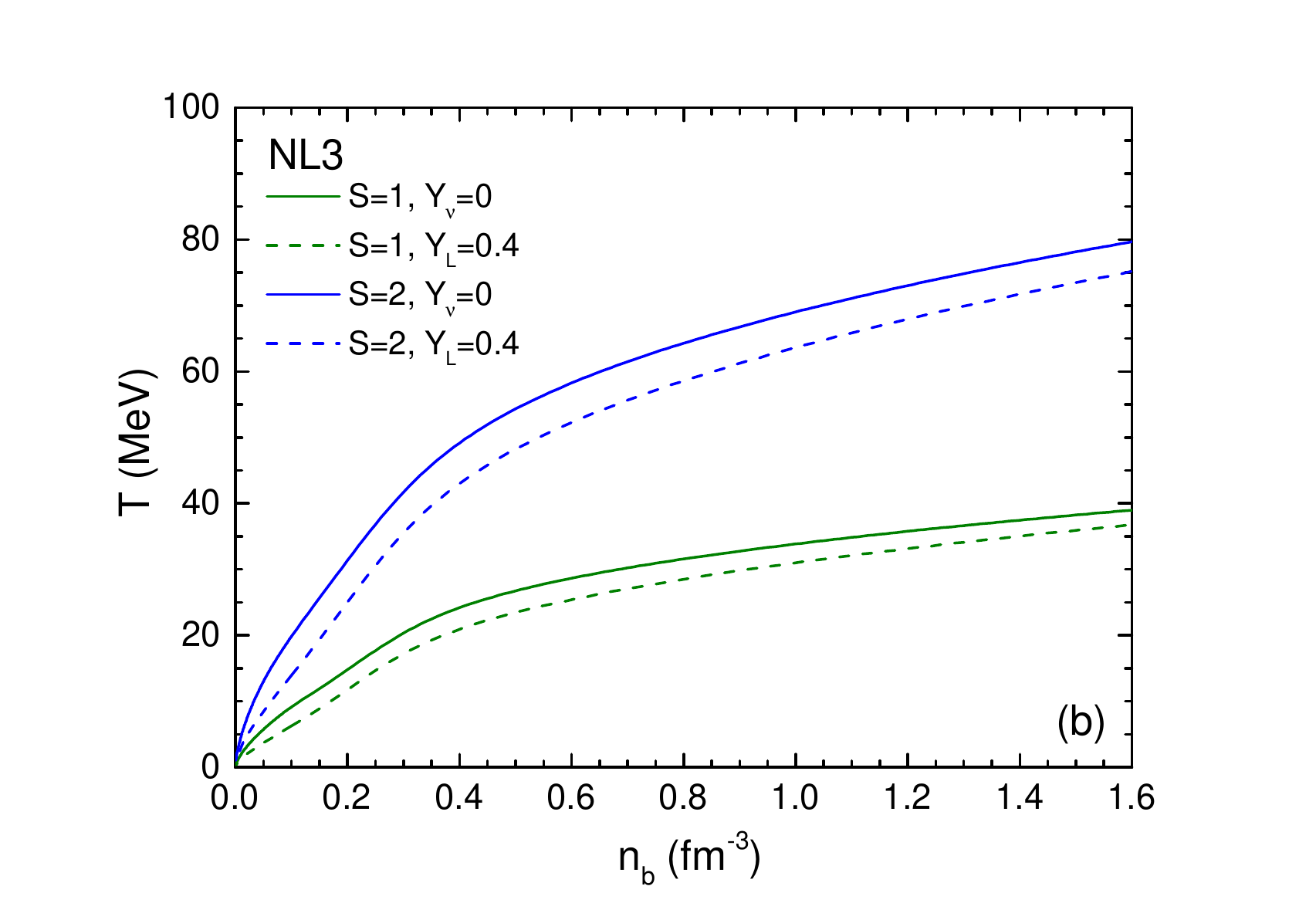}
  \caption{Temperature $T$ as a function of baryon number density $n_b$ for entropy per baryon $S=1$ and $S=2$, under neutrino-free conditions ($Y_\nu=0$) and at a fixed lepton fraction $Y_L=0.4$. 
  Panels (a) and (b) show the results for NL3L-50 and NL3, respectively.
  }
  \label{Fig:4}
\end{figure}

In Fig.~\ref{Fig:4}, we compare the results obtained with NL3 and NL3L-50, which have substantially different symmetry-energy slopes. 
In neutrino-free matter, the NL3 model, with $L=118$ MeV, predicts systematically lower temperatures than NL3L-50 in the density range above the nuclear saturation density. 
At fixed entropy per baryon, the temperature is determined by the total entropy density, which depends on the particle fractions of the constituent species. 
Variations in the symmetry energy affect the proton fraction under beta equilibrium and consequently modify the thermodynamic properties of the matter.
The comparison between the two $S$ values also illustrates the role of isentropic constraint in determining the temperature of dense matter.
A different behavior is found when the lepton fraction is fixed at $Y_L=0.4$. 
In this case, the temperature profiles obtained with NL3 and NL3L-50 are very similar at each fixed entropy per baryon. 
This reduced sensitivity to $L$ is associated with the modified equilibrium composition under neutrino trapping, 
which reduces the differences in particle fractions between the two models, together with the contribution of neutrinos to the total entropy density.
%Thus, the sensitivity of the temperature profiles to $L$ is substantially reduced compared to the neutrino-free case. 
%This contrast suggests that the influence of the symmetry energy on the thermal properties of protoneutron-star matter depends strongly on the imposed lepton constraint. 
%When the lepton fraction is fixed, the resulting matter composition differs from that of neutrino-free matter, modifying how variations in the symmetry energy are reflected in the temperature profile.

\section{Conclusions}
\label{sec:conc}

In this work, we have investigated the effects of the nuclear symmetry-energy slope $L$ on the properties of dense matter and neutron stars within the NL3L family of RMF models. 
The NL3L models with $L=30$ and $50$ MeV are compatible with the observational constraints considered in this work.
For the models and parameter range considered here, both the mass and radial extent of the mixed phase increase with $L$ in the maximum-mass hybrid stars. 
The radial distributions of the individual pasta configurations also change with $L$, indicating that the symmetry-energy slope can influence the internal phase structure in addition to the global stellar properties.

We have further examined the temperature profiles of isentropic matter under neutrino-free conditions and at a fixed lepton fraction of $Y_L=0.4$. 
For neutrino-free matter, the NL3 model, with $L=118$~MeV, predicts lower temperatures than NL3L-50 at suprasaturation densities. 
When the lepton fraction is fixed at $Y_L=0.4$, the temperature profiles of the two models are very similar.

Taken together, these results illustrate the broad range of dense-matter and neutron-star properties that can be affected by the symmetry-energy slope, from global mass–radius relations to internal phase structures and thermal profiles. 
Further investigations incorporating additional nuclear and astrophysical constraints and exploring a broader range of thermodynamic conditions will help clarify the role of the symmetry energy in the structure and evolution of neutron stars.

\section*{Acknowledgments}
This work is supported by the National Natural Science
Foundation of China (Grants No. 12305148, No. 12505159, No. 12175109).

\end{document}